\documentclass[11pt]{article}
\usepackage[utf8]{inputenc}
\usepackage[T1]{fontenc}
\usepackage{lmodern}
\usepackage[margin=1in]{geometry}
\usepackage{graphicx}
\usepackage{longtable,booktabs,array,calc,needspace}
\usepackage{caption}
\usepackage{enumitem}
\setlist{itemsep=2pt,topsep=4pt}
\usepackage[hidelinks]{hyperref}
\title{How well do consumer reference data measure migration between United States counties? A comparison with tax records, 1992--2019}
\author{Junjun Yin\\
Data Science Program\\
Columbian College of Arts \& Sciences\\
George Washington University, Washington, DC 20052\\
j.yin@gwu.edu}
\date{}
\begin{document}
\maketitle
\begin{abstract}
\noindent Consumer reference files, which list the past addresses of most adults in the United States, are increasingly used to study residential moves, but how well they measure migration between places is not established. We compare county-to-county moves built from a July 2020 snapshot of one such file, with 564 million person records and 682 million moves, against Internal Revenue Service migration data for every year from 1992 to 2019 and against American Community Survey flows from 2005. The file agrees with both on where people move and with neither on how many move and when. Across county pairs the correlation of log flows is 0.75 to 0.87 in single years and 0.84 to 0.90 when five years are pooled, and between states the correlation with the survey is 0.94 to 0.96. Against the survey, which covers all county pairs, the file has too few moves of 100 to 400 km and, after 2015, too many beyond 800 km. The number of moves per tax-record migrant, however, ranges from 0.25 to 1.47 across years, and 13 single months hold 15\% of all dated moves. One in six moves carries the same date as the address before it; unless these are dropped, agreement after 2015 collapses. We give rules for using such data: drop same-date moves, pool years, and use shares and spatial structure, not levels or timing.
\end{abstract}

\section*{Introduction}

Internal migration in the United States is measured mainly from three kinds of source. The decennial census and the American Community Survey ask where people lived one or five years earlier; the Current Population Survey does the same for a smaller sample; and the Internal Revenue Service (IRS) matches the addresses on tax returns filed in consecutive years (Molloy et al.~2011; Jia et al.~2023). Each has limits. Surveys are samples and cannot support flows between small areas. The IRS data cover every pair of counties but suppress pairs with few returns, cover only people who file, and changed method in 2011 in a way that produced unexplained swings in the published flows (Gross 2005; Pierce 2015; Hauer and Byars 2019; DeWaard et al.~2022). None of these sources follows a person through more than one move.

Consumer reference files offer something different. Compiled by commercial vendors from credit headers, utility connections, change-of-address filings and other records, they list the addresses at which a person has been recorded, with a date for each. They have been used to study the effects of rent control (Diamond et al.~2019), housing stability (Phillips 2020) and neighborhood change. Phillips (2020) showed that such a file registers the moves that follow known events, such as a hurricane or the demolition of public housing. Comparisons with the American Community Survey and census estimates find that the files undercount the population and under-represent young adults, renters, people with low incomes and racial and ethnic minorities (Ramiller et al.~2024; Agostini et al.~2025). Agostini et al.~(2025) correct one such file with census data and test the corrected estimates against survey counts of movers between counties.

What has received less attention is how well the files themselves measure migration flows between places: how many people move from one county to another, how far, and when. A file can cover the population well and still measure flows badly, if addresses are recorded late, dated when the vendor received them and not when the person moved, or added in batches. This paper asks that question for one widely used file. We build every move in the file and compare county-to-county flows with IRS data for each of the 28 pairs of filing years from 1992--93 to 2019--20, and with American Community Survey (ACS) flows for 2005--09, 2010--14 and 2015--19.

We find that the answer depends on what is asked of the data. The geography of flows is measured well: which pairs of counties exchange many movers, what share of moves cross a state line in most years, and how moves are distributed over distance. The volume and the timing of moves are not: the number of recorded moves per year bears little relation to the number of people who moved, and recorded dates cluster in a small number of months. We also identify a class of records, moves dated the same as the preceding address, that must be removed before the data are used.

\section*{Data and methods}

\subsection*{Consumer reference data}

The source is the Infutor CRD4 consumer reference file, July 2020 snapshot. Each record has a person identifier, year and month of birth where known, and up to ten addresses, the most recent first. Each address has a house number, city, state, ZIP code, county code, an effective date (year and month) and the coordinates of the ZIP code centroid. Names and street names were not carried into the analysis files.

The file holds 564.3 million person records with 1,396.1 million addresses, all with a five-digit ZIP code. An address was kept if its effective date was a valid year and month no later than July 2020, which 1,344.6 million (96.3\%) are. For each person the dated addresses were sorted by date; where two carried the same date, they were ordered as in the source, the one listed as more recent last. Consecutive addresses with the same house number and ZIP code were then collapsed into one stay, which gave 1,239.7 million stays. A move is a pair of consecutive stays, and its date is the effective date of the later one. There are 682.1 million moves; 55.2\% of persons have at least one, and 1.2\% have no dated address. The distance of a move is the great-circle distance between the two ZIP code centroids. County codes are missing for 0.4\% of moves, which are left out of county flows. Of all moves, 24.4\% are within a ZIP code, 42.5\% are between counties and 22.6\% are between states; the median distance is 13 km. We verified against the raw file, for 6.65 million addresses, that ZIP codes, states and effective dates in the analysis files match the source exactly.

The file is a snapshot, not a panel. A person's addresses and dates are those on record in July 2020, and nothing in the file shows when a given address was added to it.

\subsection*{Same-date moves}

16.4\% of moves carry the same year and month as the stay before them. We call these same-date moves and report every comparison twice, with and without them.

\subsection*{Tax-record data}

The IRS Statistics of Income county-to-county inflow files were assembled for the 28 pairs of filing years from 1992--93 to 2019--20; the 2020--21 pair is not used because the snapshot ends in July 2020 and holds only the first months of that pair. The files come in two formats, one spreadsheet per destination state through 2010--11 and one national table from 2011--12, and were stacked into a single table; the 1990--91 and 1991--92 files, in a third format, were not used. Each file lists, for a destination county, the origin counties from which a minimum number of returns arrived, with the number of returns and of exemptions; exemptions approximate people and are used as the count of migrants (Gross 2005). Rows for people who did not move, summary rows (totals by state, region and for small flows combined) and foreign origins were removed, which leaves flows between pairs of distinct counties. The files list 75,000 to 91,000 county pairs a year through 2012--13 and 36,000 to 60,000 from 2013--14, when the minimum number of returns for a county pair to be listed was raised from 10 to 20 (Internal Revenue Service 2015).

\subsection*{Survey data}

The ACS asks where each person aged one or over lived a year earlier. The Census Bureau's five-year county-to-county flow files for 2005--09, 2010--14 and 2015--19 give the estimated number of movers per year for every pair of counties with a sampled mover, 238,000 to 270,000 pairs in each file, with no suppression of small flows. They are sample estimates, published only as five-year averages because single years are too thin, and we use them only in that form. Each estimate carries a margin of error (90\%). The median flow is 18 to 23 movers a year; in 82\% to 84\% of county pairs the margin of error is at least as large as the estimate, and these pairs hold 31\% to 34\% of all movers. Comparisons that sum over many pairs, such as shares by distance or flows between states, are therefore reliable, and comparisons pair by pair are not. Movers from abroad and from Puerto Rico were dropped. Each file was compared with recorded moves and IRS migrants summed over the five pairs of filing years that begin in its window.

\subsection*{Comparison}

A pair of filing years compares addresses on returns filed, for most people, in the spring of two consecutive years. We assigned each move to a pair of filing years by shifting its date back three months, so that a move dated from April of one year to March of the next falls in the pair that begins in the first of those years. Moves between different counties were then counted by origin county, destination county and pair of filing years, once with all moves and once with same-date moves left out. Of all moves, 655.5 million are dated from April 1992 to March 2020, the span of the 28 pairs.

Three quantities are compared for each pair of years, on the county pairs the IRS lists: the ratio of recorded moves to IRS migrants; the correlation across county pairs of the logarithms of the two flows, with the Spearman rank correlation as a check; and the share of migrants who cross a state line. Correlations are computed on pairs with at least one recorded move, and the share of IRS-listed pairs with none is reported. Because the IRS lists only larger flows, we also report recorded moves on all county pairs.

To reduce the effect of dating errors, flows were pooled over five windows of five years, 1995--99 to 2015--19, each made of the five pairs of filing years that begin in it, and the same comparisons made on county pairs listed by the IRS in all five years of a window. Distance between counties is the great-circle distance between county centers, taken as the mean position of recorded addresses in the county. IRS and ACS flows exist only for county pairs, so the same county distances are used for all three sources. They describe moves between neighboring counties poorly, which limits what any county-level comparison can say about short moves; the file alone can be examined at ZIP code level.

The two sources do not measure the same thing, and exact agreement is not expected. The IRS counts people whose address changed between two filings, once, and only if they filed in both years. The file counts recorded moves: a person who moves twice in a year is counted twice, and non-filers are included.

\subsection*{State flows and fitted models}

Two comparisons use the six pairs of filing years from 2005--06 to 2010--11, which precede the change in IRS method, and the 48 contiguous states and the District of Columbia. The first uses the IRS state-to-state inflow files, which are not limited to larger flows at this level, against recorded moves summed to states.

The second fits models of destination choice to each source. For movers leaving county \(i\), the probability of choosing county \(j\) is proportional to \(m_j f_{ij}\), where \(m_j\) is the 2010 census population of \(j\), and the probabilities sum to one over the destinations available from \(i\). Two forms of \(f\) are fitted. In the first, \(f\) is a power of distance, \(d_{ij}^{-\gamma}\), the usual gravity model. In the second, the exponent takes one value below a break distance and another above it, with \(f\) continuous at the break. Parameters are estimated by maximum likelihood, each migrant counting as one choice. Because the IRS lists only larger flows, the destinations available from each origin are those the IRS lists for it in these years, and the file is fitted on the same pairs, which hold 79\% of its moves between counties. Fit is summarized by the gain in log-likelihood per 100 migrants over the first model and by the share of flows reproduced, the sum over pairs of the smaller of the observed and fitted flow divided by the total.

\section*{Results}

\subsection*{Recorded dates cluster in a few months}

The number of recorded moves per month is far from smooth (Fig. 1). From 1992 to 2019 there are 555 million moves dated after the previous address. Thirteen of the 336 months each hold more than three times the median of the surrounding two years, and together they hold 14.8\% of these moves. The largest, August 2006, has 10.6 million, 8.7 times its surroundings. The spikes fall mainly between 2005 and 2010, with earlier ones in 1993 and 2001--2002 and a broad rise from 1998 to 2000, when recorded moves reach 44 to 51 million a year against 11 to 29 million in the years after. From 2011 the monthly series is smooth, with a seasonal peak in summer and no month above 1.4 times its surroundings.

\begin{figure}[tbp]
\centering
\includegraphics[width=1\linewidth]{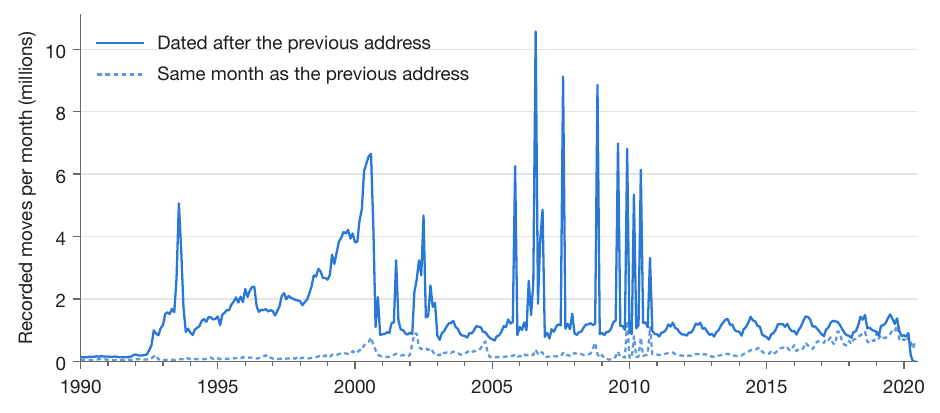}
\caption{\textbf{Recorded moves by month, 1990--2020.} Number of moves in the file by the year and month of the later address. Solid line, moves dated after the preceding address; dashed line, moves with the same year and month as the preceding address.}
\label{fig:1}
\end{figure}

Month-to-month changes of this size cannot reflect how people moved. They are consistent with addresses entering the file in batches and receiving the date of entry, though the file itself does not record how it was compiled.

Same-date moves follow a different course. They are under 10\% of moves in most years to 2000, 10\% to 28\% from 2001 to 2015, and then rise to 30\% in 2016 and 42\% in 2019.

\subsection*{The number of moves does not track the number of migrants}

On county pairs listed by the IRS, the number of recorded moves per IRS migrant ranges from 0.25 in 1992 to 1.47 in 1999 (Fig. 2a; Table 1). It is between 0.32 and 0.95 from 2001 to 2010 and between 0.27 and 0.43 from 2011 to 2019. IRS migrants, by contrast, number 9 to 12 million in nearly every year. The year-to-year course of the ratio follows the heaping of dates described above and not any change in migration. Summed over all years, the file records 162 million moves on IRS-listed pairs against 285 million IRS migrants.

\begin{figure}[tbp]
\centering
\includegraphics[width=1\linewidth]{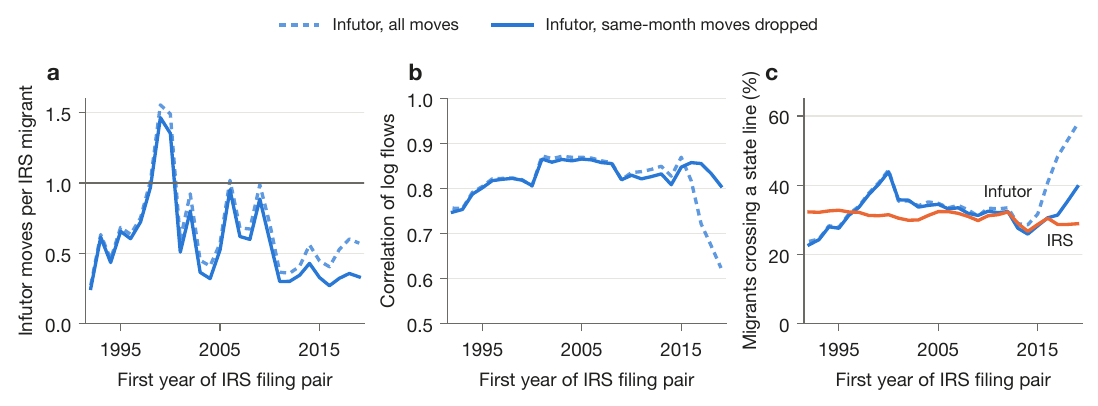}
\caption{\textbf{Agreement with IRS migration data by year.} County pairs listed by the IRS in each pair of filing years, 1992--93 to 2019--20. Solid lines, same-date moves dropped; dashed lines, all moves. \textbf{a}, Recorded moves per IRS migrant (exemptions). \textbf{b}, Correlation across county pairs of log recorded moves and log IRS migrants. \textbf{c}, Share of migrants crossing a state line in the file and in the IRS data.}
\label{fig:2}
\end{figure}

The file also records moves on pairs the IRS does not list. In a typical year 73\% of recorded county-to-county moves fall on IRS-listed pairs (range 56\% to 85\%), so about a quarter of recorded moves are between pairs of counties for which tax records publish nothing.

\needspace{24\baselineskip}
{\small
\begin{longtable}[]{@{}lrrrrrrrrrr@{}}
\caption*{\textbf{Table 1. The file against IRS migration data, by pair of filing years.} County pairs listed by the IRS. Pairs, number of county pairs listed; IRS, migrants (exemptions) in millions; File, recorded moves on the same pairs in millions; Ratio, recorded moves per IRS migrant; \emph{r}, correlation across pairs of log recorded moves and log IRS migrants; \emph{r}\textsubscript{s}, Spearman rank correlation. The last three columns give the share of migrants crossing a state line (\%) in the IRS data and in the file. Same-date moves are dropped except in the columns marked ``all''.}\tabularnewline
\toprule
Filing years & Pairs & IRS & File & Ratio & \emph{r} & \emph{r}\textsubscript{s} & \emph{r}, all & IRS & File & File, all \\
\midrule
\endfirsthead
\toprule
Filing years & Pairs & IRS & File & Ratio & \emph{r} & \emph{r}\textsubscript{s} & \emph{r}, all & IRS & File & File, all \\
\midrule
\endhead
1992--93 & 75,123 & 9.17 & 2.31 & 0.25 & 0.75 & 0.59 & 0.76 & 32 & 23 & 24 \\
1993--94 & 75,005 & 9.19 & 5.66 & 0.62 & 0.75 & 0.63 & 0.76 & 32 & 24 & 24 \\
1994--95 & 77,190 & 9.27 & 4.04 & 0.44 & 0.79 & 0.67 & 0.79 & 33 & 28 & 28 \\
1995--96 & 76,402 & 8.93 & 5.87 & 0.66 & 0.80 & 0.70 & 0.81 & 33 & 28 & 28 \\
1996--97 & 78,257 & 9.24 & 5.59 & 0.60 & 0.82 & 0.73 & 0.82 & 32 & 31 & 32 \\
1997--98 & 78,921 & 9.35 & 6.76 & 0.72 & 0.82 & 0.73 & 0.82 & 32 & 34 & 34 \\
1998--99 & 80,200 & 9.68 & 9.39 & 0.97 & 0.82 & 0.74 & 0.82 & 31 & 37 & 38 \\
1999--00 & 80,873 & 9.86 & 14.45 & 1.47 & 0.82 & 0.73 & 0.82 & 31 & 40 & 41 \\
2000--01 & 81,568 & 9.89 & 13.39 & 1.35 & 0.81 & 0.71 & 0.81 & 32 & 44 & 44 \\
2001--02 & 81,085 & 10.03 & 5.11 & 0.51 & 0.87 & 0.80 & 0.87 & 30 & 36 & 35 \\
2002--03 & 79,206 & 9.89 & 7.93 & 0.80 & 0.86 & 0.79 & 0.87 & 30 & 36 & 36 \\
2003--04 & 79,314 & 10.09 & 3.69 & 0.37 & 0.86 & 0.80 & 0.87 & 30 & 34 & 34 \\
2004--05 & 81,654 & 10.34 & 3.32 & 0.32 & 0.86 & 0.80 & 0.87 & 31 & 34 & 35 \\
2005--06 & 85,317 & 10.84 & 5.69 & 0.52 & 0.87 & 0.80 & 0.87 & 32 & 34 & 35 \\
2006--07 & 83,655 & 10.26 & 9.78 & 0.95 & 0.86 & 0.79 & 0.87 & 32 & 33 & 34 \\
2007--08 & 85,569 & 10.36 & 6.43 & 0.62 & 0.86 & 0.79 & 0.86 & 32 & 34 & 34 \\
2008--09 & 83,102 & 10.00 & 6.00 & 0.60 & 0.86 & 0.79 & 0.86 & 31 & 32 & 33 \\
2009--10 & 78,317 & 9.65 & 8.56 & 0.89 & 0.82 & 0.74 & 0.82 & 30 & 31 & 31 \\
2010--11 & 81,133 & 9.78 & 5.79 & 0.59 & 0.83 & 0.75 & 0.84 & 31 & 32 & 33 \\
2011--12 & 89,527 & 11.54 & 3.47 & 0.30 & 0.82 & 0.75 & 0.84 & 32 & 32 & 33 \\
2012--13 & 91,459 & 11.87 & 3.58 & 0.30 & 0.83 & 0.76 & 0.84 & 32 & 32 & 34 \\
2013--14 & 45,448 & 10.14 & 3.50 & 0.35 & 0.83 & 0.76 & 0.85 & 29 & 28 & 29 \\
2014--15 & 36,001 & 7.43 & 3.19 & 0.43 & 0.81 & 0.73 & 0.83 & 27 & 26 & 29 \\
2015--16 & 46,889 & 10.39 & 3.42 & 0.33 & 0.85 & 0.77 & 0.87 & 29 & 28 & 32 \\
2016--17 & 60,137 & 14.40 & 3.90 & 0.27 & 0.86 & 0.78 & 0.82 & 30 & 31 & 41 \\
2017--18 & 49,058 & 10.94 & 3.54 & 0.32 & 0.86 & 0.78 & 0.72 & 29 & 31 & 48 \\
2018--19 & 47,974 & 10.57 & 3.78 & 0.36 & 0.83 & 0.75 & 0.67 & 29 & 35 & 53 \\
2019--20 & 51,445 & 11.80 & 3.93 & 0.33 & 0.81 & 0.71 & 0.62 & 29 & 40 & 58 \\
\bottomrule
\end{longtable}
}

\subsection*{The geography of flows agrees}

Across county pairs, the correlation between the logarithms of recorded moves and of IRS migrants is 0.75 to 0.82 from 1992 to 2000, 0.82 to 0.87 from 2001 to 2010 and 0.81 to 0.86 from 2011 to 2019, with same-date moves dropped (Fig. 2b). Rank correlations are lower by 0.06 to 0.16 and follow the same course. Agreement holds through years in which the ratio of the two volumes changes threefold: the file records too many or too few moves in a year, but spreads them over county pairs in the right proportions. At most 2\% of IRS-listed pairs have no recorded move in any year from 1995 on, and about 1\% or less from 1998 to 2010.

Pooling five years raises the correlation to 0.84 for 1995--99 and 0.89 to 0.90 for the four later windows (Table 2; Fig. 3 shows 2005--09). The rank correlation is 0.78 to 0.84. For pairs with at least 1,000 IRS migrants in the window, the correlation is 0.84 to 0.90, so agreement is not driven by the many small pairs.

\begin{figure}[tbp]
\centering
\includegraphics[width=0.6\linewidth]{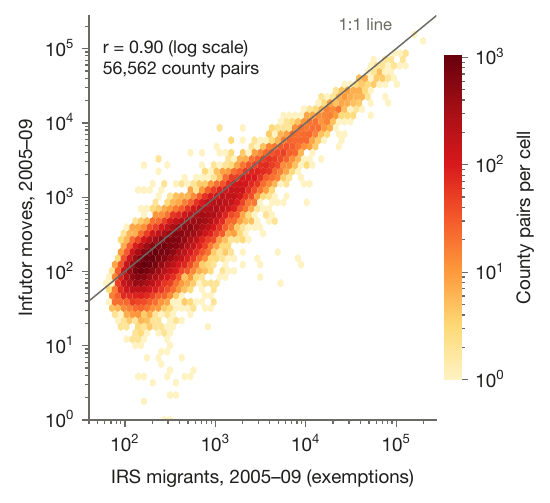}
\caption{\textbf{County pairs, 2005--09.} Recorded moves against IRS migrants for county pairs listed by the IRS in all five pairs of filing years, same-date moves dropped; both axes logarithmic. Shading gives the number of county pairs per cell.}
\label{fig:3}
\end{figure}

\subsection*{State flows and fitted models agree}

Two further comparisons use filing years 2005--06 to 2010--11. Between states, where the IRS data are not limited to larger flows, the file and the IRS agree almost exactly: across the 2,352 ordered pairs of the 48 contiguous states and the District of Columbia, the correlation of log flows is 0.99, on 25.8 million recorded moves and 33.4 million IRS migrants.

The second comparison asks whether an analyst who fitted a model of destination choice would reach the same conclusions from either source. On the county pairs the IRS lists, two models fitted to IRS migrants and to recorded moves give similar parameters (Table 3). The exponent of a single power law of distance is 1.39 for the IRS and 1.28 for the file. When the exponent is allowed to change at a break, it is 1.82 and 1.67 below the break and 0.73 and 0.69 above it, with the break at 273 and 283 km. Allowing the break improves the fit by a similar amount in the two sources, and the share of flows the models reproduce is 0.66 to 0.69 for the IRS and 0.68 to 0.70 for the file. The file gives a somewhat weaker effect of distance than the IRS does, but the form of the relationship and the place where it changes are the same.

\needspace{13\baselineskip}
{\small
\begin{longtable}[]{@{}llrrrrr@{}}
\caption*{\textbf{Table 3. Models of destination choice fitted to IRS migrants and to recorded moves.} County pairs listed by the IRS, filing years 2005--06 to 2010--11, contiguous United States; 60.2 million IRS migrants and 44.4 million recorded moves, same-date moves dropped. \(\gamma\), exponent of distance below and above the break; Gain, log-likelihood gained per 100 migrants over the first model; Share, share of flows reproduced.}\tabularnewline
\toprule
Source & Distance effect & \(\gamma\), short & \(\gamma\), long & Break (km) & Gain & Share \\
\midrule
\endfirsthead
\toprule
Source & Distance effect & \(\gamma\), short & \(\gamma\), long & Break (km) & Gain & Share \\
\midrule
\endhead
IRS & One exponent & 1.39 & -- & -- & 0.0 & 0.66 \\
IRS & Two ranges & 1.82 & 0.73 & 273 & 5.9 & 0.69 \\
File & One exponent & 1.28 & -- & -- & 0.0 & 0.68 \\
File & Two ranges & 1.67 & 0.69 & 283 & 5.2 & 0.70 \\
\bottomrule
\end{longtable}
}

\subsection*{Long moves are overstated in some years}

The IRS share of migrants crossing a state line is steady, between 27\% and 33\% in every year. The file's share, on the same pairs and with same-date moves dropped, is 23\% in 1992, rises to 44\% in 2000, is 31\% to 36\% from 2001 to 2012, falls to 26\% in 2014 and rises again to 40\% in 2019 (Fig. 2c). The two agree to within six percentage points from 2001 to 2017 and diverge at both ends of the series: the file is five to ten points below the IRS from 1992 to 1995, and six to twelve points above it in 1998--2000 and in 2018--2019.

The distribution of moves over distance shows the same thing in more detail (Fig. 4). For 2005--09 and 2010--14 the shares of the two sources in eight distance bands differ by 1.5 percentage points at most. For 2000--04 the file puts 22.8\% of moves beyond 800 km where the IRS has 16.5\%, and for 2015--19 it puts 20.8\% there against 16.6\%; in both windows the excess is offset by fewer moves under 50 km.

\begin{figure}[tbp]
\centering
\includegraphics[width=1\linewidth]{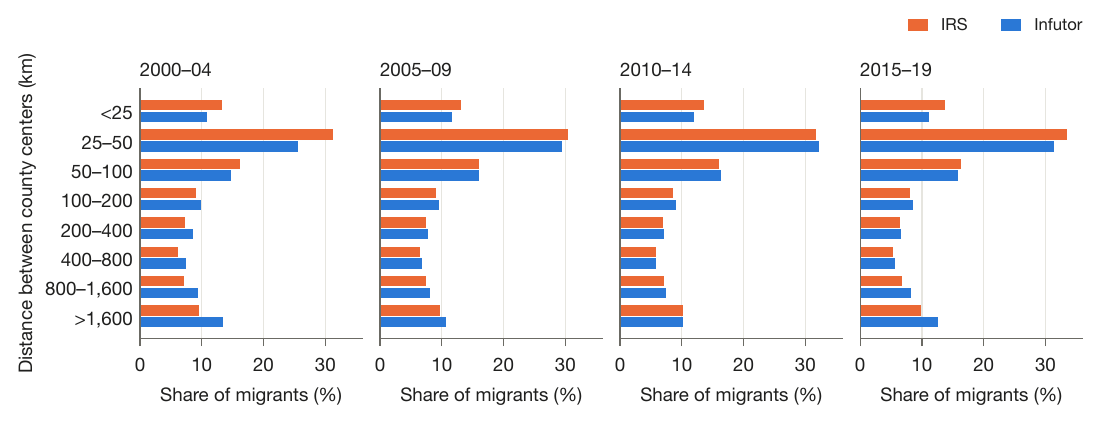}
\caption{\textbf{Distribution of migrants over distance, IRS-listed pairs.} Share of IRS migrants and of recorded moves in eight bands of distance between county centers, for four five-year windows, on county pairs listed by the IRS; same-date moves dropped.}
\label{fig:4}
\end{figure}

On all county pairs, including those the IRS does not list, the file's share crossing a state line is higher, 45\% to 49\% in most years from 1997 and above 50\% in 1998--2000 and 2017--2019, because pairs with few migrants are mostly distant pairs. This is a difference in what the sources include and not an error in either.

\subsection*{A survey benchmark}

The ACS gives a check that does not depend on tax filing and that covers every pair of counties. It counts 16.9 to 17.9 million movers a year between counties, of whom 42\% cross a state line. The file records 0.55 moves per ACS mover in 2005--09 and 0.33 to 0.34 in the two later windows, so the shortfall in volume seen against the IRS is confirmed (Table 2).

At the level of states, where survey samples are large, the file and the ACS agree closely: across some 2,580 ordered pairs of states the correlation of log flows is 0.94 to 0.96 in the three windows. At the level of counties the ACS is too noisy to be a sharp test, as its margins of error indicate. On pairs listed by the IRS in all five years, the correlation between the file and the IRS is 0.89 to 0.90, between the ACS and the IRS 0.74 to 0.75, and between the ACS and the file 0.67 to 0.70. On pairs with at least 1,000 IRS migrants the three figures are 0.88 to 0.90, 0.83 to 0.85 and 0.77 to 0.82. The two sources built from records agree with each other better than either agrees with the survey, and the file agrees with the survey somewhat less than tax records do. Pairs with a recorded move account for 96\% to 97\% of ACS movers.

On all county pairs, the file's share of moves crossing a state line is 46\% in 2005--09 and in 2010--14, four points above the ACS, and 53\% in 2015--19, eleven points above it. On the pairs the IRS lists, the three sources agree to within two points in the first two windows (25\% to 30\%), and the file is four points above the other two in 2015--19.

The distribution over distance on all pairs shows where the file differs (Fig. 5). It has too few moves of 100 to 400 km: 16\% to 19\% of its moves against 24\% in the ACS, in every window. It has too many beyond 800 km: 28\% against 24\% to 25\% in the first two windows, and 36\% against 25\% in 2015--19. The deficit at 100 to 400 km is not peculiar to the file. On IRS-listed pairs the IRS shows it as well, with 14\% to 16\% of migrants in that range against 19\% to 21\% in the ACS and 15\% to 17\% in the file. One group that would produce this pattern is students, whom the ACS counts where they study and whom tax records and consumer files largely miss, but we have not tested this.

\begin{figure}[tbp]
\centering
\includegraphics[width=1\linewidth]{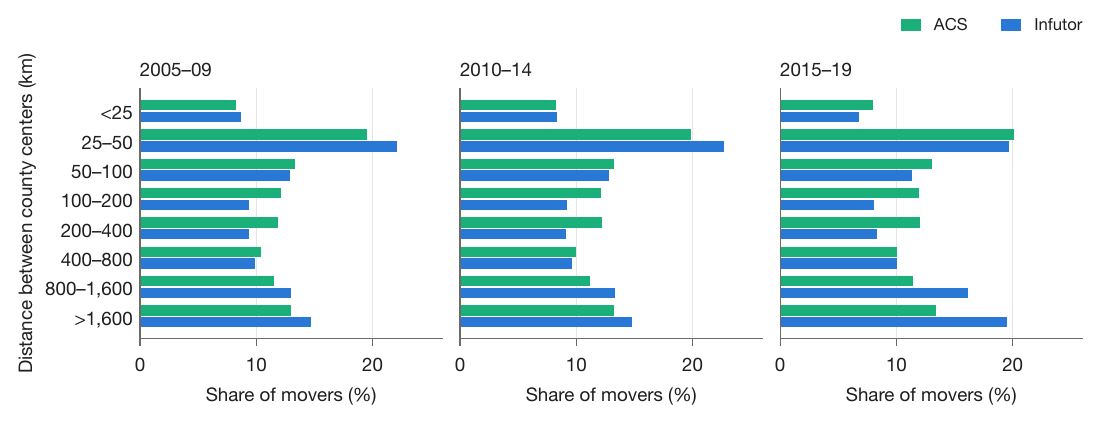}
\caption{\textbf{Distribution of movers over distance, all county pairs.} Share of ACS movers and of recorded moves in eight bands of distance between county centers, for the three ACS five-year files, on all pairs of counties; same-date moves dropped.}
\label{fig:5}
\end{figure}

\needspace{24\baselineskip}
{\small
\begin{longtable}[]{@{}lrrrrr@{}}
\caption*{\textbf{Table 2. The file against IRS and ACS data in five-year windows.} Same-date moves dropped. County-pair correlations with the ACS are on pairs listed by the IRS in all five years. The ACS five-year files begin with 2005--09.}\tabularnewline
\toprule
& 1995--99 & 2000--04 & 2005--09 & 2010--14 & 2015--19 \\
\midrule
\endfirsthead
\toprule
& 1995--99 & 2000--04 & 2005--09 & 2010--14 & 2015--19 \\
\midrule
\endhead
\emph{Against IRS data, pairs listed in all five years} & & & & & \\
County pairs & 53,981 & 54,838 & 56,645 & 33,854 & 38,030 \\
Recorded moves per IRS migrant & 0.90 & 0.67 & 0.72 & 0.39 & 0.32 \\
Correlation of log flows & 0.84 & 0.89 & 0.90 & 0.89 & 0.89 \\
Rank correlation & 0.78 & 0.82 & 0.84 & 0.82 & 0.82 \\
Correlation, pairs with 1,000 or more IRS migrants & 0.84 & 0.87 & 0.90 & 0.88 & 0.90 \\
\emph{Against ACS data} & & & & & \\
ACS movers between counties per year (millions) & -- & -- & 17.7 & 16.9 & 17.9 \\
Recorded moves per ACS mover & -- & -- & 0.55 & 0.33 & 0.34 \\
Correlation of log flows between states & -- & -- & 0.96 & 0.95 & 0.94 \\
Correlation, county pairs: ACS and file & -- & -- & 0.70 & 0.70 & 0.67 \\
Correlation, county pairs: ACS and IRS & -- & -- & 0.75 & 0.74 & 0.74 \\
Same, 1,000 or more IRS migrants: ACS and file & -- & -- & 0.82 & 0.80 & 0.77 \\
Same, 1,000 or more IRS migrants: ACS and IRS & -- & -- & 0.85 & 0.83 & 0.84 \\
Crossing a state line, all pairs: ACS (\%) & -- & -- & 42.5 & 41.7 & 41.9 \\
Crossing a state line, all pairs: file (\%) & -- & -- & 46.0 & 46.1 & 53.4 \\
\bottomrule
\end{longtable}
}

\subsection*{Same-date moves must be dropped}

Until 2015 it makes little difference whether same-date moves are kept: the correlation with the IRS changes by about 0.02 at most. After 2015 it matters a great deal. With same-date moves kept, the correlation falls from 0.87 in 2015 to 0.62 in 2019, and the share crossing a state line rises from 32\% to 58\% (Fig. 2b,c, dashed lines). With them dropped, the correlation stays between 0.81 and 0.86.

Same-date moves are therefore not ordinary moves with a coarse date. In recent records they are disproportionately long, and they do not match the geography of migration seen in tax records. They appear to arise where several of a person's addresses entered the file together with one date, so that their order, and hence which address is origin and which destination, is not known.

Dropping them does not repair the most recent years fully: the share crossing a state line still rises to 35\% in 2018 and 40\% in 2019 against 29\% in the IRS.

\section*{Discussion}

A consumer reference file measures where people move much better than it measures how many move or when. The pattern of flows across county pairs agrees with tax records at a correlation near 0.9 once years are pooled and at 0.99 between states, and with survey flows between states at 0.94 to 0.96. The annual number of recorded moves, on the other hand, is governed by how the file was compiled: it ranges from a quarter to one and a half times the number of tax-record migrants, and a few months hold a large share of all dates.

These results suggest six rules for using such data to study migration.

\begin{enumerate}
\def\labelenumi{\arabic{enumi}.}
\item
  Drop moves dated the same as the preceding address. They are one in six of all moves, they make no difference before 2015, and after 2015 they destroy agreement with tax records.
\item
  Do not read levels or trends in migration from counts of recorded moves. Neither the annual total nor its change over time reflects the number of people moving.
\item
  Pool years. Five-year windows give higher and steadier agreement than single years, and they average over the months in which dates are heaped.
\item
  Prefer shares and spatial structure to counts: which destinations movers from a place choose, and how that varies with distance and population. These are the quantities on which the file and tax records agree.
\item
  Treat 1998--2000 and 2018--2019 with caution where long moves matter. In both, the file overstates the share of moves that cross a state line by six to twelve percentage points; before 1996 it understates it.
\item
  Expect moves of 100 to 400 km to be under-recorded relative to survey data, by five to eight percentage points of all moves between counties. Tax records share this feature, so agreement between the two record-based sources does not rule it out.
\end{enumerate}

The timing of moves needs separate comment, because consumer reference data are attractive for studying displacement after disasters and other dated events. Between 2005 and 2010 single months hold several times the usual number of dates. A study that looks for a rise in moves out of a place in a given month in that period would need to show that the rise is not one of these. From 2011 the monthly series is smooth, and timing may be more usable, though we have no external check on monthly dates.

The file has two advantages over tax records that this comparison cannot measure. It records moves between pairs of counties that tax records suppress, about a quarter of all its county-to-county moves, and it links a person's moves into a history. Neither can be validated against the IRS data, and both are reasons to use such files in spite of the limits shown here.

Several limits apply to the comparison itself. Neither benchmark is a gold standard. The IRS data omit non-filers, suppress small flows and are known to be unreliable after 2011 (DeWaard et al.~2022); the ACS is a sample whose county-pair estimates are noisy, and it counts movers by where they lived a year before the interview, not moves. Where the file departs from both, as in the share of long moves after 2015, the fault is most likely the file's; where the two benchmarks themselves differ, as at 100 to 400 km, we cannot say which is closer to the truth. We have one snapshot of one vendor's file, and other vendors and other vintages may differ. We do not assess coverage of the population by age, tenure or race, which others have done (Ramiller et al.~2024; Agostini et al.~2025).

\section*{Data availability}

The consumer reference data are proprietary and were used under license from the vendor; they cannot be shared by the author. IRS migration data and ACS county-to-county flow files are public. The summary tables behind Tables 1 to 3 and the figures (comparisons by year and by window, monthly totals and shares by distance band) are available from the author on request; counts for individual county pairs are not shared.

\section*{Code availability}

Code for all analyses and figures is available from the author on request.

\section*{References}

\begin{itemize}
\item
  Agostini, G., Young, R., Fitzpatrick, M., Garg, N. \& Pierson, E. Inferring fine-grained migration patterns across the United States. \emph{Nat. Commun.} \textbf{17}, 1265 (2025). doi:10.1038/s41467-025-68019-2
\item
  DeWaard, J. et al.~User beware: concerning findings from the post 2011--2012 U.S. Internal Revenue Service migration data. \emph{Popul. Res. Policy Rev.} \textbf{41}, 437--448 (2022). doi:10.1007/s11113-021-09663-6
\item
  Diamond, R., McQuade, T. \& Qian, F. The effects of rent control expansion on tenants, landlords, and inequality: evidence from San Francisco. \emph{Am. Econ. Rev.} \textbf{109}, 3365--3394 (2019). doi:10.1257/aer.20181289
\item
  Gross, E. Internal Revenue Service area-to-area migration data: strengths, limitations, and current trends. Paper presented at the annual meetings of the American Statistical Association; IRS Statistics of Income (2005).
\item
  Hauer, M. \& Byars, J. IRS county-to-county migration data, 1990--2010. \emph{Demogr. Res.} \textbf{40}, 1153--1166 (2019). doi:10.4054/DemRes.2019.40.40
\item
  Internal Revenue Service. \emph{SOI migration data users guide and record layouts, 2013--2014}. IRS Statistics of Income (2015). https://www.irs.gov/pub/irs-soi/1314inpublicmigdoc.pdf
\item
  Jia, N., Molloy, R., Smith, C. \& Wozniak, A. The economics of internal migration: advances and policy questions. \emph{J. Econ. Lit.} \textbf{61}, 144--180 (2023). doi:10.1257/jel.20211623
\item
  Molloy, R., Smith, C. L. \& Wozniak, A. Internal migration in the United States. \emph{J. Econ. Perspect.} \textbf{25}, 173--196 (2011). doi:10.1257/jep.25.3.173
\item
  Phillips, D. C. Measuring housing stability with consumer reference data. \emph{Demography} \textbf{57}, 1323--1344 (2020). doi:10.1007/s13524-020-00893-5
\item
  Pierce, K. SOI migration data: a new approach. \emph{Stat. Income Bull.} (Summer 2015).
\item
  Ramiller, A., Song, T., Parker, M. \& Chapple, K. Residential mobility and big data: assessing the validity of consumer reference datasets. \emph{Cityscape} \textbf{26}(3), 227--239 (2024).
\end{itemize}

\section*{Author contributions}

The author is solely responsible for all aspects of the work.

\section*{Competing interests}

The author declares no competing interests.

\end{document}